# Adhesion-Guided Coordination Growth and High-Resolution Patterning of Wafer-Scale Conductive Metal-Organic Framework Films

Zhichao Pan[1#], Shuangjie Zhang[2#], Tongyang Zhao[1], Zhanpeng Cui[2], Chenghao Liu[1], Shuhuan Chen[1], Bin Jiang[1], Lindong Wu[3], Yi Liu[1], Hao Chen[1], Haoyang Zhang[1], Jinkun Guo[1], Haolin Zhong[1], Shengyuan Liu[2], Yinghong Li[2], Tianyang Chen[4], Ze-Fan Yao[5], Yu-Qing Zheng[2]*, and Jin-Hu Dou[1]*

[1]Key Laboratory of Polymer Chemistry and Physics of Ministry of Education, School of Materials Science and Engineering, Peking University, Beijing 100871, China.

[2]Beijing Advanced Innovation Center for Integrated Circuits, School of Integrated Circuits, Peking University, Beijing 100871, China

[3]School of Integrated Circuits, Southeast University, Nanjing 214026, China.

[4]School of Science and Engineering, The Chinese University of Hong Kong (Shenzhen), Longgang, Shenzhen, Guangdong 518172, China.

[5]College of Chemistry and Molecular Engineering, Peking University, Beijing 100871, China.

*Corresponding authors: doujinhu@pku.edu.cn and zhengyq@pku.edu.cn

# Abstract

Conductive crystalline porous metal-organic frameworks (MOFs), with coupled electro-ionic transport, are promising materials for sensing and neuromorphic electronics. However, their implementations are impeded by the lack of wafer-scale integration, which requires the homogeneous film growth on substrates. Here, we report a mussel-inspired, adhesion-guided coordination growth strategy of wafer-scale continuous MOF films. Metal-ligand coordination confined by ligand adhesion and metal-ion releasing at the solid-liquid interface between metal source and ligand solution enables site-defined formation of MOFs. This strategy is widely applicable to diverse conductive MOFs and substrates. The films exhibit conductivities an order of magnitude higher than those of pelletized counterparts and retain their conductivity after 1,000 bending cycles. We further demonstrate conductive MOF film patterning with a record resolution of 500 nm and fabricate, for the first time, electrochemical transistor (MOFECT) arrays with a density over $10^5$ devices $cm^{-2}$. These arrays exhibit uniform memory windows across the wafer and reproducible synaptic weight modulation over 1,600 programming pulses. Experimentally programmed conductance states enable neural-network inference with over 98% recognition accuracy, demonstrating programmable synaptic plasticity. These results establish a complementary metal-oxide-semiconductor (CMOS)-compatible integration strategy for conductive MOFs, demonstrating their potential in micro- and nano-manufacturing platforms.

# Introduction

Conductive metal-organic frameworks (MOFs) are crystalline coordination networks that combine structural robustness with chemical programmability[1-4]. Their two-dimensional $\pi$-$d$ conjugated frameworks and vertically aligned nanopores endow them with exceptional properties, particularly coupled ion-electron transport, making them attractive for emerging neuromorphic electronics and sensing[5-7]. Despite their intriguing properties, scalable electronic devices based on conductive MOFs have yet been realized as it requires growing and patterning highly crystalline films with high spatial fidelity on suitable substrates (Fig. 1a). Such capability has historically been central to the semiconductor technologies, from silicon to emerging two-dimensional materials, yet remains underdeveloped for conductive MOFs. As a result, complementary metal-oxide-semiconductor (CMOS)-compatible microfabrication has yet been realized for conductive MOFs, and their transport properties are still predominantly measured using pressed pellets, microcrystals, or transferred films[3,8-11].

This bottleneck largely originates from the spatiotemporal mismatch between metal-ion supply and coordination during film growth. In conventional solution synthesis, nucleation happens throughout the bulk solution phase wherever metal ions and ligands meet, yielding microcrystal suspension rather than continuous films on the substrate required for device integration (Fig. 1d). While existing methods, such as layer-by-layer assembly[12-15], vapor-phase conversion[16,17], and electrochemical deposition[18] have advanced conductive MOF thin films, they generally regulate growth sites by diffusion, phase boundaries or post-growth transfer processes. Simultaneously achieving wafer-scale continuity, crystallinity, conformal coating, and submicron patterning therefore remains difficult. We therefore reasoned that this limitation could be addressed by relocating the metal source from the bulk solution to the target substrate itself, so that coordination reactions are spatially defined before nucleation begins.

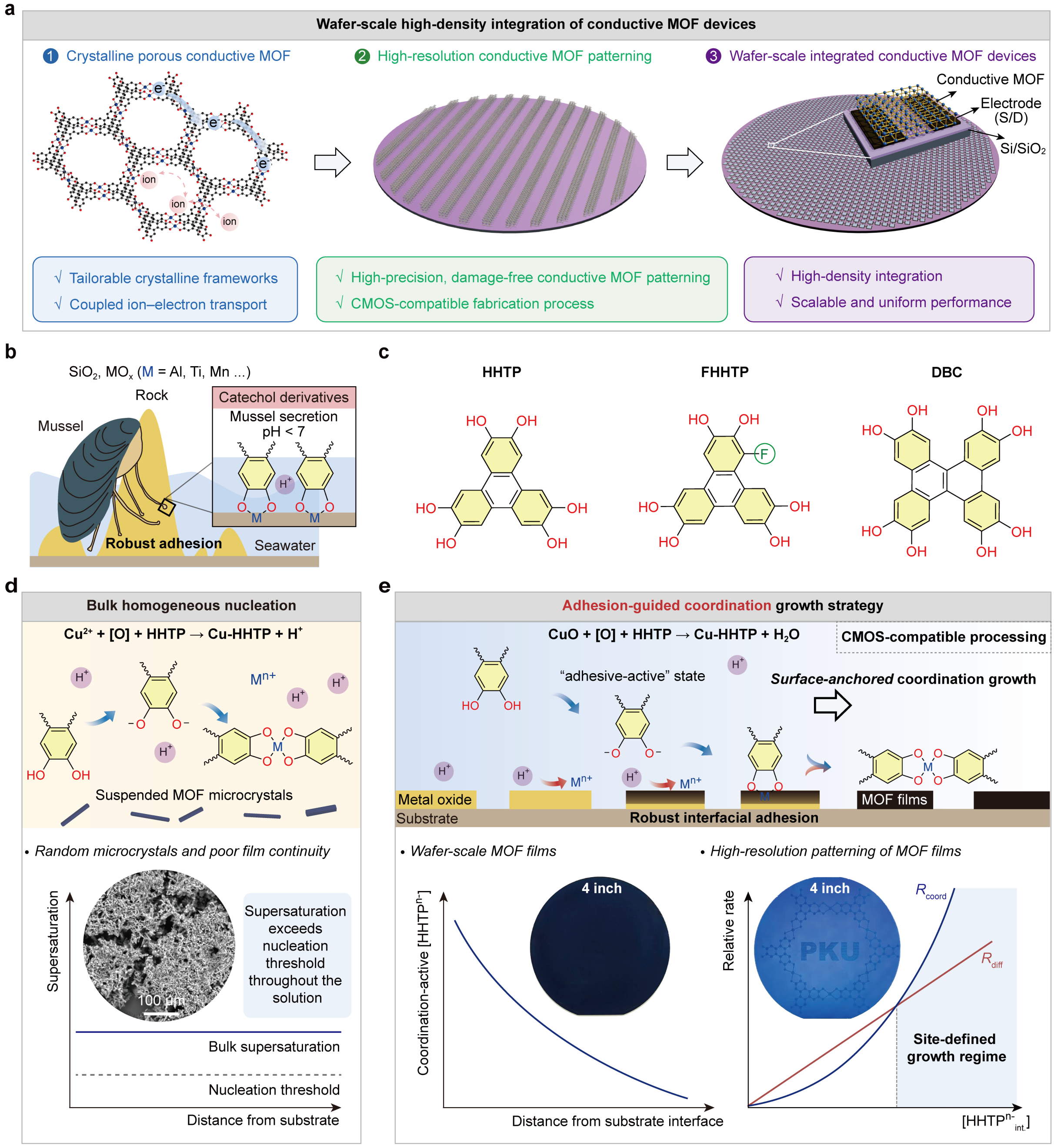

**Fig. 1 | Adhesion-guided coordination growth strategy for wafer-scale Cu-HHTP thin films and high-precision patterning. a**, Conceptual illustration of the pathway from conductive MOF materials to wafer-scale integrated device architectures. Left: crystalline porous conductive MOFs with coupled ion-electron transport. Middle: a CMOS-compatible high-resolution strategy for wafer-scale patterning of conductive MOFs. Right: a wafer-scale integrated MOF device architecture. **b**, Schematic illustration of mussel-inspired interfacial ligand adhesion on the target substrate. **c**, Molecular structures of the organic ligands for

conductive MOF synthesis. **d**, Conventional MOF growth dominated by homogeneous nucleation: a spatially unconfined HHTP concentration profile promotes bulk nucleation, yielding randomly distributed microcrystals and discontinuous films. Inset: representative SEM image. **e**, Adhesion-guided interfacial coordination growth enabling wafer-scale Cu-HHTP thin films and high-resolution patterning: interfacial enrichment of coordination-active deprotonated HHTP ($[HHTP^{n-}]$) confines coordination growth to the metal oxide site surface. Inset: representative optical microscope (OM) images of wafer-scale (left), high-resolution patterned (right) Cu-HHTP thin films.

Inspired by the exceptional underwater adhesion of mussel, where catechol-rich proteins form robust coordination bonds with metal oxide or silicate surfaces under acidic conditions (Fig. 1b), we report an adhesion-guided coordination growth strategy for catecholate conductive MOF thin films (Fig. 1c). In this strategy, a patterned metal oxide layer (e.g., CuO) functions as a spatially encoded precursor to release metal ions locally at the solid-liquid interface, where they are immediately captured by catechol-containing ligands to initiate *surface-anchored* coordination growth (Fig. 1e). This design recouples precursor supply with interfacial reaction kinetics, suppresses parasitic bulk nucleation, and converts the precursor pattern directly into a continuous, highly crystalline conductive MOF film. This interfacial coordination paradigm enables the bottom-up, transfer-free fabrication of conductive MOF films conformally on both planar substrates and complex three-dimensional architectures, delivering a record-high patterning resolution down to 500 nm, together with high electrical conductivity and mechanical robustness. Beyond film fabrication, this strategy enables wafer-scale integration of high-density MOF electrochemical transistor (MOFECT) arrays, with uniform device characteristics and reproducible synaptic plasticity. By mapping experimentally programmed conductance states to neural-network weights, we further demonstrate neuromorphic inference with recognition accuracy exceeding 98%, opening a promising avenue for wafer-scale molecular-framework electronics.

## *Surface-anchored* growth of wafer-scale highly crystalline conductive MOF thin films

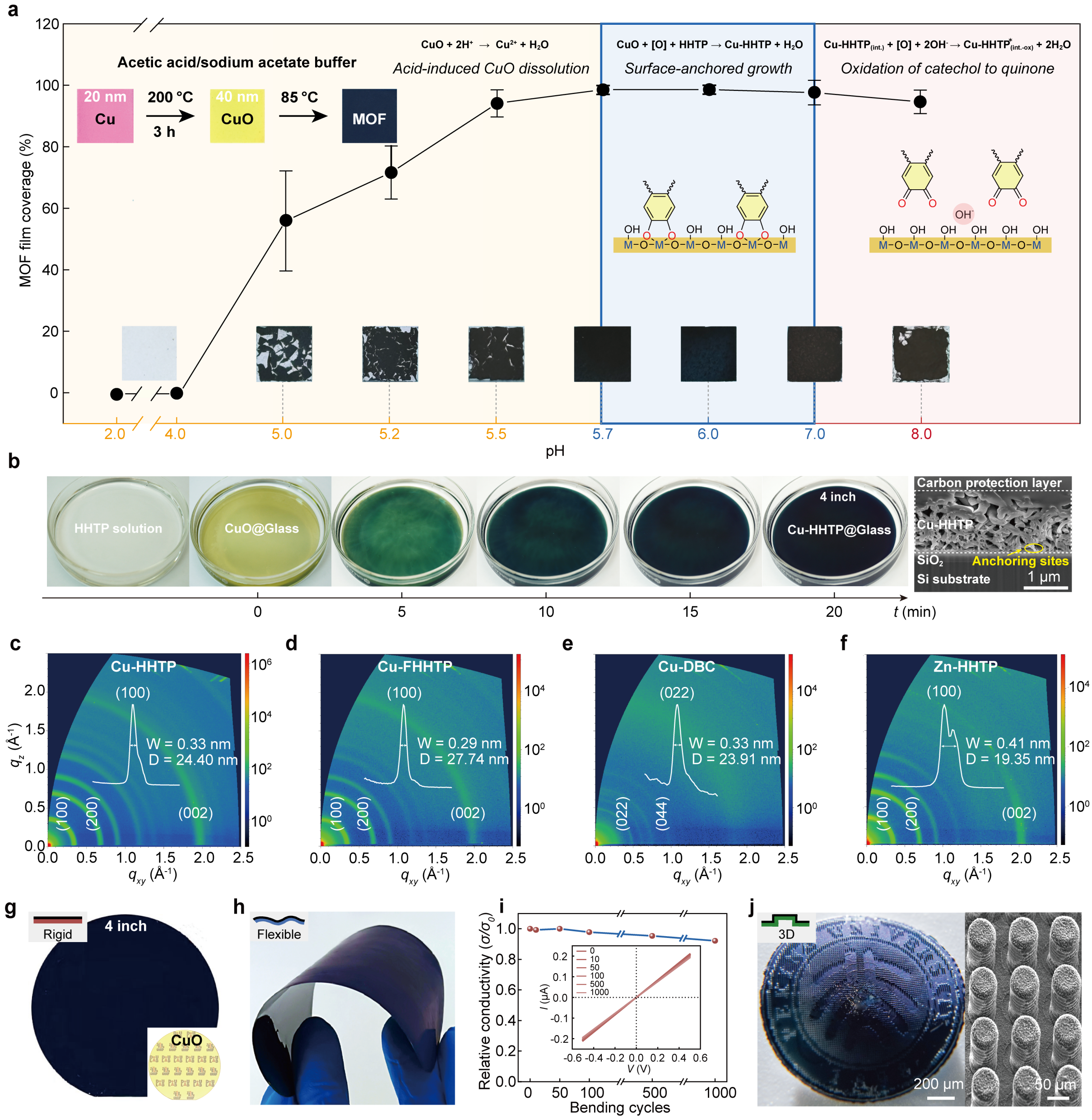

**Fig. 2 | *Surface-anchored* growth and structural characterization of wafer-scale conductive MOF thin films.** **a**, pH-dependent Cu-HHTP film formation at a fixed HHTP concentration ($3.92 \times 10^{-4}$ M). **b**, Time-dependent evolution of wafer-scale Cu-HHTP films, with a cross-sectional FIB-SEM image showing the *surface-anchored* Cu-HHTP layer after reaction. **c-f**, GIWAXS patterns of Cu-HHTP (**c**), Cu-FHHTP (**d**), Cu-DBC (**e**), and Zn-HHTP (**f**) films. Insets show line profiles of the dominant diffraction peaks used for Scherrer analysis, with the corresponding coherent domain sizes. **g-j**, *Surface-anchored* wafer-scale conformal growth of Cu-HHTP films on various substrates, including 4-inch transparent glass (**g**, inset:

CuO-coated glass before reaction), flexible PI (**h**), bending-cycle-dependent electrical stability on PI with representative current-voltage (*I-V)* curves in the inset (**i**), and three-dimensional microstructured alumina ceramic substrates with corresponding SEM images (**j**).

Using an adhesion-guided coordination growth strategy, we realized wafer-scale *surface-anchored* growth of highly crystalline conductive MOF films. A thin layer of Cu was first thermally evaporated onto a silicon/silicon dioxide (Si/$SiO_2$) substrate, followed by subsequent oxidation in ambient air at 200 °C to form a crystalline and smooth CuO layer. When immersed in an aqueous solution of 2,3,6,7,10,11-hexahydroxytriphenylene (HHTP, $3.92 \times 10^{-4}$ M) ligand at 85 °C, this oxide layer serves as a localized metal-ion supply to promote uniform interfacial MOF nucleation, resulting in wafer-scale continuous MOF films growth directly on the substrate (Supplementary Fig. 1 and Note 1).

As solution pH plays a vital role in mussel adhesion chemistry by regulating catechol protonation, metal-catechol coordination, and catechol oxidation[19,20], we found that similar principles apply to the adhesion-guided coordination growth of Cu-HHTP. When varying the pH of HHTP solution from 2.0 to 8.0 while keeping the HHTP concentration and CuO precursor loading constant, a strong pH dependence of film continuity, with three representative growth regimes, was revealed (Fig. 2a).

Under strongly acidic conditions (pH 2.0-5.5), only discontinuous MOF domains remained on the substrate, and no discernible MOF film was observed below pH 4.0. This is likely because rapid CuO dissolution releases $Cu^{2+}$ faster than it can be consumed by interfacial coordination. The excess $Cu^{2+}$ then diffuses into the bulk solution, promoting homogeneous nucleation and preventing continuous substrate-confined film formation. In contrast, when pH was increased to 5.7-7.0, compact and continuous MOF films were reproducibly obtained. In this pH window, CuO dissolution is suppressed, as confirmed by inductively coupled plasma optical emission spectroscopy (ICP-OES) (Supplementary Fig. 2 and Note 2), while HHTP ligand is sufficiently deprotonated to form reactive [$HHTP^{n-}$] species. The moderated metal-ion flux reduces bulk supersaturation, whereas the activated ligand enables rapid capture of locally generated $Cu^{2+}$ at the oxide interface. Together, these effects favor adhesion-guided heterogeneous nucleation over bulk homogeneous nucleation, thereby confining MOF growth to the substrate surface.

When the solution became weakly basic (pH 8.0), further deprotonation rendered HHTP more susceptible to oxidation into a semiquinone/quinone form, which reduces $\pi$-electron density and weakens metal-ligand coordination as well as interfacial adhesion. This leads to partial film detachment and dispersion into the solution, analogous to adhesion failure in mussel-inspired systems under alkaline conditions[19,20]. These results indicate that solution pH regulates the balance between metal-ion generation, ligand coordination activity, and interfacial adhesion, thereby modulating the competition between homogeneous nucleation in solution and adhesion-confined heterogeneous nucleation at the interface.

To evaluate the scalability and uniformity of the conductive MOF films, the *surface-anchored* growth of Cu-HHTP was conducted on a 4-inch glass wafer, when the CuO coated substrate was immersed in HHTP solution, a gradual color change was observed as the MOF film formed on the substrate, and full coverage can be achieved within 20 min (Fig. 2b and Supplementary Video 1). Grazing-incidence wide-angle X-ray scattering (GIWAXS) measurements collected from multiple locations across the wafer showed consistent peak positions and intensities, confirming uniform crystallinity over the entire substrate (Supplementary Fig. 3). Cross-sectional focused ion beam-scanning electron microscopy (FIB-SEM) revealed the conversion of the CuO precursor into a continuous Cu-HHTP films, together with well-defined interfacial contact between the film and substrate (Fig. 2b), consistent with the *surface-anchored* growth mode. At the microscale, SEM images showed crack-free and void-free films spanning from micrometer to millimeter length scales (Supplementary Fig. 4), while atomic force microscope (AFM) further revealed the transformation of the initial granular CuO surface into a dense and continuous MOF network composed of vertically interwoven crystallites (Supplementary Fig. 5). At the atomic scale, high-resolution transmission electron microscopy (HR-TEM) revealed well-defined lattice fringes with an interplanar spacing of ~1.9 nm, consistent with theoretical predictions and further confirming the high crystallinity of the Cu-HHTP film[21] (Supplementary Fig. 6).

The generality of the adhesion-guided coordination growth strategy was demonstrated in four representative conductive MOF systems, including Cu-HHTP, Cu-FHHTP, Cu-DBC, and Zn-HHTP, constructed from three different $\pi$-conjugated organic ligands and two metal ions. SEM images show that all films exhibit continuous and crack-free morphologies without observable voids, indicating that this growth strategy is compatible with different coordination chemistries and framework structures (Supplementary Fig. 7 and Note 3). GIWAXS measurements reveal sharp and well-defined Bragg reflections for all samples, showing both in-plane and out-of-plane $\pi$-$\pi$ stacking features, with no detectable residual metal oxide phases, confirming high crystallinity and phase purity across all systems (Figs. 2c-f; Supplementary Figs. 8-12). The Cu-HHTP films exhibited an electrical conductivity of 0.67 S $cm^{-1}$ (Supplementary Fig. 13), which is higher than typical values for pressed pellets and comparable to that of high-quality conductive MOF thin films (Supplementary Table 1). These results further confirm that the *surface-anchored* growth process yields electronically functional films suitable for device integration.

The *surface-anchored* nature of this strategy further enables conformal MOF film coating on substrates with different geometries and compositions. Since $Cu^{2+}$ is released in situ from the pre-deposited CuO layer, the MOF growth is spatially confined to the target surface, allowing the MOF film to replicate the underlying substrate geometry rather than nucleate randomly in solution. Continuous MOF films were therefore obtained on $Si/SiO_2$ wafer, transparent glass, flexible polyimide (PI), and micro structured alumina ceramic (Figs. 2g, h and j, Supplementary Fig. 14). The PI-supported film retained ~92% of its initial conductivity after 1000 bending cycles (Fig. 2i), with no obvious delamination, confirming the robust interfacial adhesion enabled by direct surface growth. This interfacial confinement is further highlighted by the conformal and uniform MOF coating over complex, protruding features, as revealed by SEM and energy-dispersive X-ray spectroscopy (EDS) mapping (Fig. 2j, Supplementary Figs. 15, 16). Collectively, these results demonstrate that adhesion-guided coordination growth enables transfer-free integration of high-quality conductive MOF films on both planar and topographically complex substrates.

## Wafer-scale high-resolution patterning of conductive MOF films

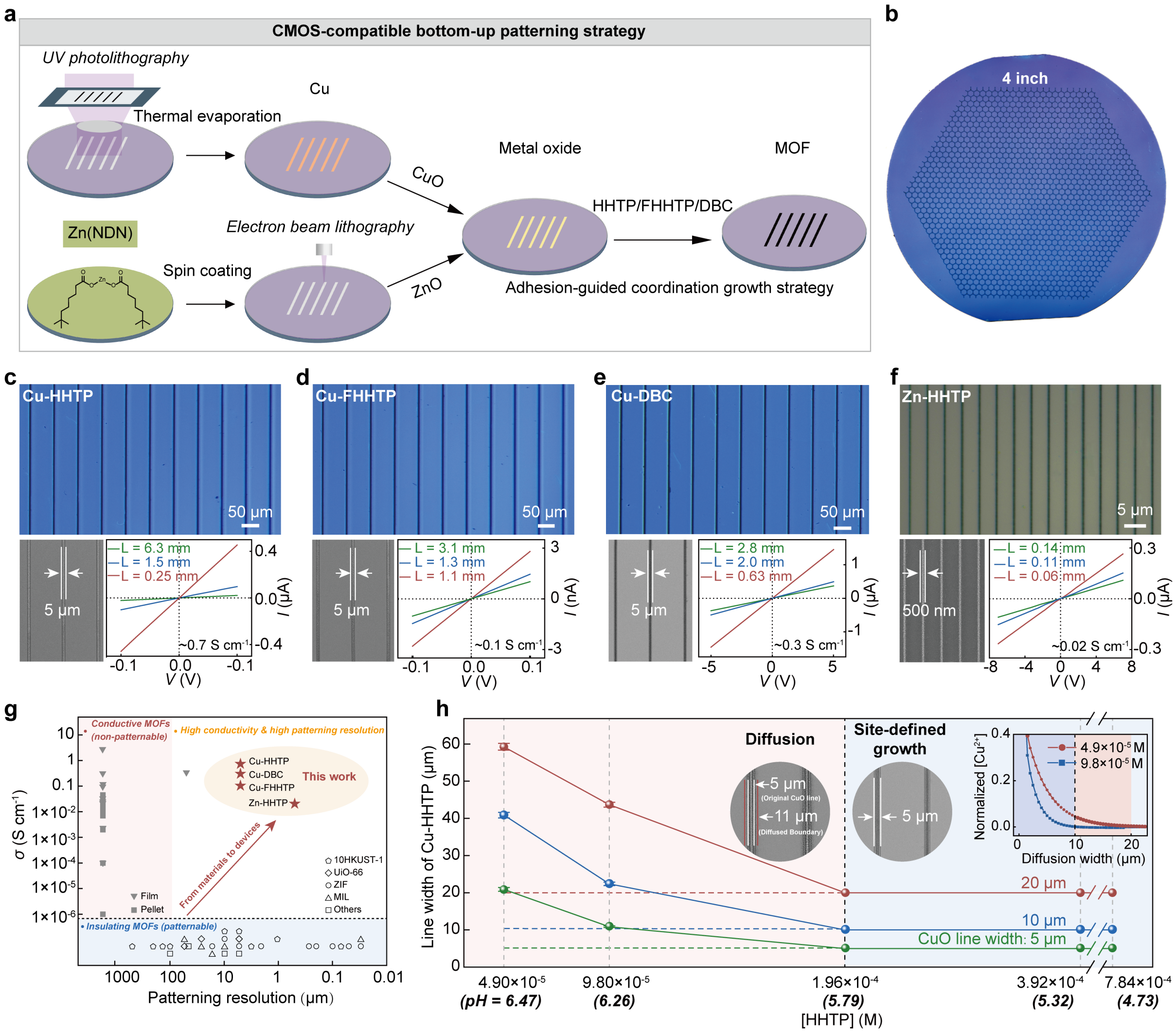

**Fig. 3 | High-resolution patterning of conductive MOF films. a**, Schematic illustration of CMOS compatible patterning processes. **b**, Photograph of wafer-scale MOF patterns. **c-f**, Optical and SEM images of Cu-HHTP, Cu-FHHTP, Cu-DBC, and Zn-HHTP patterns, along with representative *I-V* characteristics measured from devices with different channel length. **g**, Statistical comparison of electrical conductivity and patterning resolution for reported MOF materials, including both porous conductive frameworks (Cu-HHTP, Cu-FHHTP, Cu-DBC, and Zn-HHTP) and non-conductive frameworks. **h**, Control of Cu-HHTP pattern broadening by HHTP concentration and CuO precursor linewidth. Insets show diffusion profiles predicted by Fick’s law under different precursor concentrations.

After achieving continuous, high-quality MOF film on target substrate, the next challenge is to pattern them with high spatial resolution, which is essential for large-scale device integration.

Unlike dense semiconductor materials, porous MOFs are vulnerable to conventional top-down patterning processes because photoresist infiltration, plasma treatment, or additive-based crosslinking can contaminate pores, damage frameworks, or disrupt charge-transport pathways[22-24]. We therefore developed a precursor-defined bottom-up patterning strategy that exploits the site selective nature of adhesion-guided coordination growth. Instead of patterning a preformed MOF film, the spatial information is first encoded into metal and metal-oxide precursor patterns using ultraviolet photolithography or electron-beam lithography (EBL). Specifically, the copper precursor was patterned by a lift-off process followed by thermal oxidation to generate spatially defined CuO features (Supplementary Note 4), whereas the zinc precursor was directly patterned via EBL of the precursor layer (Supplementary Note 3). Subsequent adhesion-guided coordination growth then converts these predefined precursors in situ into conductive MOF structures (Fig. 3a) by immersing substrates with patterned precursor on top into ligand solutions, confining film formation to the lithography defined regions, while preserving framework crystallinity and electronic connectivity.

Conductive MOF patterns fabricated on 4-inch wafers exhibit uniform coverage with sharp and continuous edges, faithfully replicating the underlying precursor geometries (Fig. 3b and Supplementary Fig. 17). This CMOS-compatible bottom-up patterning strategy is broadly applicable to multiple conductive MOF systems. Ultraviolet lithography enabled feature sizes down to 5 μm, while EBL further reduced the minimum feature size to 500 nm, representing the highest patterning resolution for conductive MOF films to date[22,25,26] (Supplementary Figs. 18-19 and Table 2). Electrical measurements confirmed that the patterned films retained efficient charge transport across different geometries and length scales (Figs. 3c-f and Supplementary Fig. 20). Electrical measurements confirmed that the patterned films retained efficient charge transport across different MOF systems, with conductivities ranging from ~0.02 to 0.7 S $cm^{-1}$. Notably, patterned Cu-HHTP showed conductivity comparable to continuous films, while Cu-DBC reached values of 0.3 S $cm^{-1}$, 30-fold higher than previous reports, highlighting that high-resolution patterning process does not compromise electronic performance (Figs. 3c-f, Supplementary Fig. 20 and Table 1). This strategy simultaneously combines high electrical conductivity with submicron patterning (Fig. 3g), and therefore effectively enabling direct translation from materials synthesis to device-level microfabrication.

Patterning is inherently more demanding than continuous film growth because it requires not only vertical confinement of nucleation at the substrate interface, but also lateral confinement of growth within lithographically defined boundaries. The spatial information encoded in the metal oxide precursor can only be faithfully preserved when locally released $Cu^{2+}$ is captured by ligands at the interface before it diffuses laterally or into the bulk solution. To elucidate the mechanism underlying adhesion-guided MOF pattern formation, the effect of ligand concentrations on pattern line widths was therefore systematically investigated. HHTP solutions with concentrations ranging from $4.90 \times 10^{-5}$ to $7.84 \times 10^{-4}$ M were prepared, while keeping the total ligand amount constant by adjusting the solution volume. Within the concentration range, the solution pH falls into the range between 4.71 to 6.47 (Supplementary Table 3), which is approximately within the optimized pH range for $Cu^{2+}$ release and reactive $[HHTP^{n-}]$ species formation. At low ligand concentrations ($4.90 \times 10^{-5}$ M and $9.80 \times 10^{-5}$ M), CuO precursors were only partially converted and the resulting Cu-HHTP features showed pronounced linewidth broadening, indicating that metal ion diffusion outpaced interfacial ligand capture. In contrast, when the ligand concentration was increased above $1.96 \times 10^{-4}$ M, sharp and continuous patterns were obtained with well-preserved precursor-defined geometries (Fig. 3h, Supplementary Figs. 21-26 and Table 4). This transition reflects a recoupling of metal-ion supply and coordination dynamics. Higher ligand concentration increases the probability and rate of $Cu^{2+}$ capture at the oxide/solution interface, thereby suppressing lateral diffusion and confining MOF formation to the predefined precursor regions. A similar concentration-dependent transition was also observed in the FHHTP system (Supplementary Figs. 27-33 and Table 5), further supporting the generality of this adhesion-guided growth mechanism.

To quantitatively elucidate the growth mechanism, a one-dimensional diffusion-coordination model was developed to describe the coupled generation, diffusion, and coordination of $Cu^{2+}$ (Supplementary Note 5). The model reveals that MOF growth is governed by the competition between $Cu^{2+}$ diffusion ($R_d$) and coordination reaction ($R_c$). When $R_c$ exceeds $R_d$, $Cu^{2+}$ remains confined near the CuO interface and promotes localized *surface-anchored* growth; when diffusion dominates, $Cu^{2+}$ penetrates further into solution and broadens the growth region. As both $R_c$ and $R_d$ depend on ligand concentration, HHTP concentration serves as the key parameter controlling the diffusion-coordination field and thus the growth width. Consistent with this mechanism, the model predicts a diffusion width of ~20 μm at $4.90 \times 10^{-5}$ M HHTP, whereas increasing the HHTP concentration to $9.80 \times 10^{-5}$ M reduces the diffusion width by approximately twofold (Fig. 3h and Supplementary Fig. 34), in excellent agreement with experimental observations. These results demonstrate that spatial confinement of MOF growth originates from a ligand-regulated competition between $Cu^{2+}$ diffusion and coordination consumption.

# Monolithically integrated MOF-based neuromorphic devices with programmable synaptic behavior

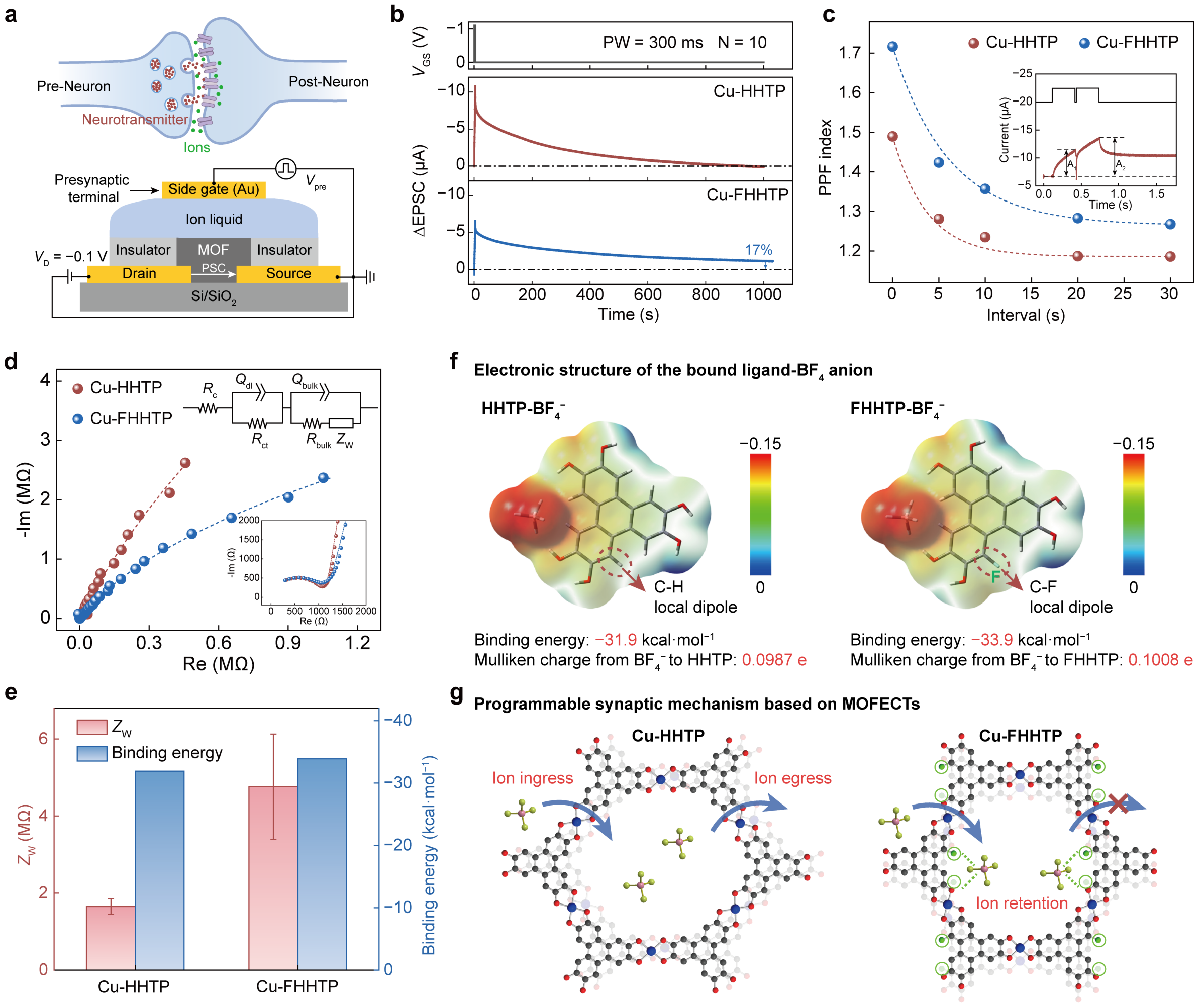

**Fig. 4 | Programmable synaptic plasticity in MOFECTs. a,** Schematic diagram of a biological synapse and structure of synaptic MOFECTs. **b,** Comparison of EPSC characteristics for Cu-HHTP and Cu-FHHTP MOFECTs under 10 consecutive potentiation pulses ($V_{GS}$ = −1.1 V, pulse width = 300 ms, and Δt = 100 ms). **c,** PPF index ($A_2/A_1$) of two kinds of MOFECTs as a function of the intervals between two voltage pulses ($V_{GS}$= −1.1 V, pulse width = 300 ms). Inset shows the postsynaptic current responses to two consecutive pulses. **d,** Nyquist spectra of IL/MOF for Cu-HHTP and Cu-FHHTP. Inset is the equivalent circuit. $R_c$: ohmic resistance between the test equipment and electrode. $R_{ct}$: the charge transfer resistance. $Q_{dl}$: electrical double-layer between electrode and ions. $Q_{bulk}$: the bulk capacitance of MOFs. $R_{bulk}$: the bulk resistance associated with mixed ionic-electronic transport. $Z_W$: resistance due to ion diffusion within MOF layers. **e,** Fitted $Z_W$ from EIS and calculated binding energy of the ligand-anion. **f,**

Calculated electrostatic potential maps of ligands bound with $BF_4^-$. **g,** Schematic illustration of the programmable synaptic mechanism based on MOFECTs. Crystal structures were redrawn from reported crystallographic data of Cu-HHTP (CCDC 2550103) [27] and Cu-FHHTP (CCDC 2490629)[21].

In biological neural networks, information is transmitted between neurons through synapses, where synaptic plasticity governs learning and memory[28] (Fig. 4a). This adaptive behavior has inspired a wide range of neuromorphic devices aimed at brain-inspired computing [29-33]. Among them, electrochemical transistors (ECTs), which operate via gate-controlled ionic doping and de-doping of the channel, closely emulate ionic dynamics in biological synapses[34,35]. Conductive MOFs are emerging as promising channel materials for such devices due to their intrinsically decoupled electronic and ionic transport pathways. In-plane $\pi$-conjugated networks and interlayer $\pi$-$\pi$ stacking enable efficient charge transport, while vertically aligned nanopores provide continuous ion migration channels. Meanwhile, interactions between ions and functional pore sites introduce confinement effects that regulate ion dynamics and retention[6,7,11]. Despite these advantages, MOF electrochemical transistor (MOFECT) arrays with synaptic functionalities have not yet been realized, largely due to the lack of scalable fabrication strategies for continuous, high-quality MOF films with high-resolution patterning capability compatible with device integration.

Leveraging adhesion-guided coordination growth and CMOS-compatible bottom-up patterning, side-gated MOFECTs were monolithically fabricated using EMIM-$BF_4$ ionic liquid (IL) as electrolyte, with Cu-HHTP and Cu-FHHTP as active channels (Fig. 4a, Supplementary Figs. 35-36 and Note 6). These two MOFs share the same metal ion and ligand backbone, differing only in the substitution of H by the electron-withdrawing F group. In this architecture, the side gate provides the pre-synaptic input. Under gate bias, the drain current exhibits a pronounced increase at negative voltage and a memory window exceeding 2 V, indicating robust and reversible synaptic behavior (Supplementary Figs. 37-38). This response originates from electric-field-driven $BF_4^-$ ion migration into the MOF nanopores, which induces reversible electrochemical doping of the channel. As a pore-accessibility control, Cu-DBC-based devices were also fabricated under the same side-gated configuration. Despite being conductive, Cu-DBC possesses smaller and less ion-accessible pores (~1.9 nm) and shows negligible gating modulation under identical bias conditions (Supplementary Fig. 39). This phenomenon highlights the critical role of ion accessibility in enabling electrochemical switching[33,36].

Taking advantage of the hysteretic behavior of Cu-HHTP and Cu-FHHTP MOFECTs, both devices were employed to emulate synaptic functions in the human brain. Under negative voltage pulses, pronounced excitatory postsynaptic currents (EPSCs) are generated, with their amplitudes and retention characteristics modulated by the pulse amplitude, width and number. Following stimulus removal, the EPSCs gradually decay toward the initial state, with stronger or more prolonged stimulation promoting longer-lasting conductance changes. This tunable retention behavior enables the modulation of synaptic plasticity from short-term to long-term regimes (Supplementary Figs. 40-41). To quantitatively probe the synaptic dynamics, the change in EPSC (ΔEPSC) under ten consecutive pulses was analyzed (Fig. 4b). Cu-HHTP exhibits complete relaxation to its initial state within 1000 s, whereas Cu-FHHTP retains ~17% of its conductance, demonstrating enhanced long-term memory. This difference is further corroborated by pair-pulse facilitation (PPF) measurements (Fig. 4c), where the PPF index ($A_2/A_1$) at a 20 ms interval was 1.72 for Cu-FHHTP and 1.49 for Cu-HHTP, indicating more efficient ion retention in Cu-FHHTP with more polar bindings than in Cu-HHTP.

To understand the origin of the different synaptic behavior in Cu-HHTP and Cu-FHHTP MOFECTs, we first examined ion-transport dynamics in the corresponding IL/MOF structures using electrochemical impedance spectroscopy (EIS) (Fig. 4d, Supplementary Fig. 42 and Note 7). In the equivalent circuit fitted to the Nyquist plots, negligible $R_c$ indicates good contact between the measurement setup and the electrode. The high-frequency semicircle corresponds to interfacial charge-transfer processes, while the low-frequency response reflects bulk transport within the MOF. Ion diffusion within the framework is captured by the Warburg element ($Z_W$), which serves as an indicator of ion-framework interactions (Supplementary Tables 6-7). Alternating signals trigger concentration fluctuations at pore mouths and enable bidirectional anion diffusion between pores and interfaces. Owing to the electrostatic effects between ions and ligands, anions possess a much higher energy barrier for outward desorption, resulting in a $Z_W$ dominated by anion desorption. Cu-FHHTP exhibited a larger $Z_W$ than Cu-HHTP, indicating slower ion transport and stronger ion retention within the fluorinated framework (Fig 4e). This difference in ion-transport dynamics provides a mechanistic basis for the prolonged conductance decay and enhanced memory retention observed in Cu-FHHTP devices.

To understand the synaptic behavior in MOFECTs, the interactions between MOF and $BF_4^-$ were revealed by density-functional theory (DFT) calculations. Lower-energy interacted structures of MOF and $BF_4^-$ considering various structures of different binding sites were built and optimized at the level of theory of B3LYP-D3BJ/def2-TZVP (Supplementary Note 8). The lowest energy structures were then selected for further analysis of binding energies and electrostatic potential (ESP) (Fig. 4f). FHHTP-$BF_4^-$ complex shows larger binding energy ~2 $kcal·mol^{-1}$ than HHTP-$BF_4^-$ complex (Figs. 4e-f). ESP analysis suggests that F substitution can enhance the local dipole associated with the C-F bonds (Supplementary Fig. 43), which assists in the binding between the electron-deficient area of the ligand and $BF_4^-$ ions[33]. Mulliken charge analysis reveals a slight increase in charge transfer from $BF_4^-$ to MOF of 0.0987 e for HHTP and 0.1008 e for FHHTP, indicating a stronger interaction between FHHTP and ions. The above results also provide molecular-level support for $Z_W$ dominated by anion desorption. Accordingly, $BF_4^-$ ions are more strongly retained in Cu-FHHTP after removal of the gate bias, leading to suppressed ion back-diffusion and a prolonged conductance decay process. In contrast, weaker interactions of MOF and $BF_4^-$ in Cu-HHTP facilitate faster ion egress, resulting in shorter memory retention. These results identify ion-framework interaction strength as a key descriptor governing ionic retention dynamics and long-term synaptic plasticity in MOFECT devices (Fig. 4g).

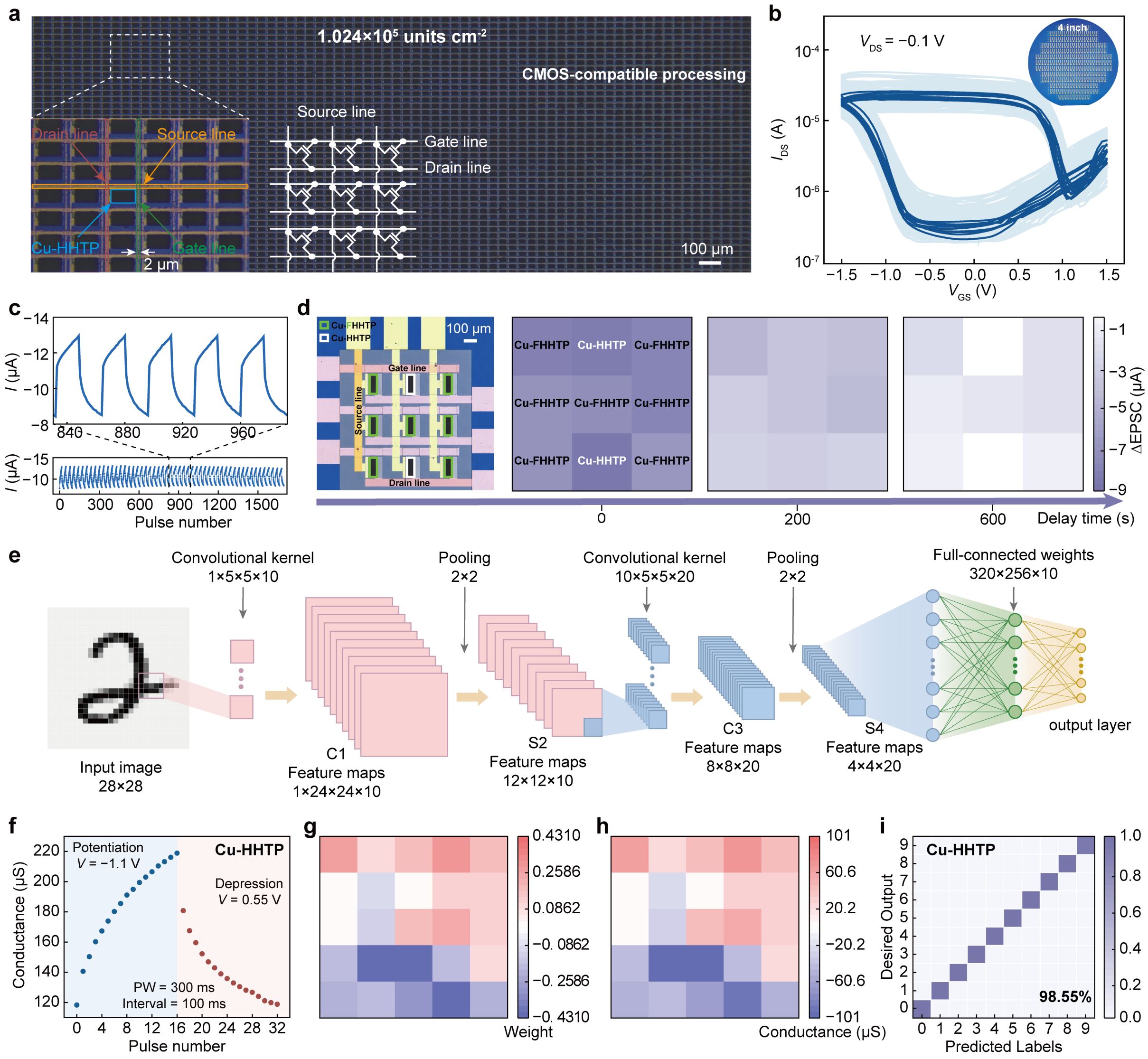

**Fig. 5 | High-density integrated MOFECT-based CNN for image recognition**. **a,** OM image of 400 × 256 interconnected MOFECTs. Insets show a magnified view of a representative region and a circuit schematic of the interconnected matrix. **b,** Hysteretic transfer characteristics of 3 × 3 MOFECT crossbar arrays fabricated across a 4-inch wafer. Inset shows a 4-inch Si/$SiO_2$ wafer integrated with 3 × 3 MOFECT crossbar arrays. **c,** Endurance characteristics of MOFECTs under programming gate pulses, with negative and positive voltages applied for LTP and LTD, respectively. Five sets of highly reproducible LTP/LTD curves are shown. **d**, Current responses of a 3 × 3 array integrating short-term Cu-HHTP and long-term Cu-FHHTP synapses. The different decay rates reveal the letter “H” over time. **e,** Schematic diagram of a simulated convolutional neural network with two convolutional kernels, two pooling layers and two fully connected layers. **f,** LTP/LTD characteristics of Cu-HHTP devices for synaptic weight

updates. **g, h,** Software-to-hardware weight mapping of the first convolutional kernel: software-trained weights (**g**) and programmed MOFECT conductance weights (**h**). **i,** Confusion matrix of recognition accuracy obtained using Cu-HHTP MOFECTs. Color bar indicates the occurrence probability of a given predicted output.

Neuromorphic computing mimics neuronal and synaptic functions in the brain, offering a promising route to reduce energy consumption in conventional computing architectures[37-39]. Leveraging adhesion-guided coordination growth and CMOS-compatible patterning, interconnected MOFECT arrays with a $400 \times 256$ crossbar architecture were monolithically fabricated (Fig. 5a, Supplementary Fig. 44 and Note 9), achieving a device density of $1.024 \times 10^5$ units $cm^{-2}$. To evaluate wafer-scale uniformity, $3 \times 3$ arrays were fabricated at multiple locations on a 4-inch wafer (Fig. 5b and Supplementary Fig. 45). Statistical analysis of 117 MOFECTs across 13 arrays yielded an average memory window of $2.036 \pm 0.069$ V, confirming excellent device-to-device uniformity (Supplementary Fig. 46). The devices also exhibited highly reproducible LTP/LTD characteristics over 1,600 programming pulses, demonstrating excellent cycle-to-cycle stability (Fig. 5c). To explore spatiotemporal information processing, a $3 \times 3$ array integrating short-term Cu-HHTP and long-term Cu-FHHTP synapses was constructed in a predefined spatial configuration (Fig. 5d). Following identical electrical pulse stimulation, array currents were recorded at 0, 50, 200 and 600 s. The initially stronger response of Cu-HHTP synapses decayed more rapidly than that of Cu-FHHTP synapses, progressively revealing the letter “H” encoded by their spatial arrangement. This temporal evolution enables dynamic pattern readout through time-point sampling, demonstrating the potential of MOFECT arrays for spatiotemporal information processing.

To evaluate the computing performance of MOFECT arrays, a convolutional neural network (CNN) was implemented for handwritten-digit recognition using the Modified National Institute of Standards and Technology (MNIST) dataset (Supplementary Note 10). The CNN comprises two convolutional layers, two pooling layers and two fully connected layers, processing $28 \times 28$-pixel images (Fig. 5e). Software training achieved an inference accuracy of 99.08% (Supplementary Fig. 47). Synaptic weight updates were emulated using 16 negative and 16 positive voltage pulses for LTP and LTD, respectively (Fig. 5f and Supplementary Fig.

48a). The trained weights were mapped onto 4-bit bipolar conductance states of a $5 \times 5$ MOFECT array, with good agreement between the software-trained weights and experimentally programmed conductance states (Fig. 5g, h and Supplementary Fig. 49). The resulting array-based inference achieved recognition accuracies of 98.55% for Cu-HHTP and 98.97% for Cu-FHHTP, approaching the software benchmark (Fig. 5i and Supplementary Fig. 48b). More broadly, the ordered porous structures of conductive MOFs offer a materials-level strategy for tailoring ion transport and ion-electron coupling to modulate synaptic plasticity, providing a foundation for programmable synaptic devices and next-generation neuromorphic electronics

## Conclusion

In summary, an adhesion-guided coordination growth strategy enables controllable *surface-anchored* growth and high-precision patterning of conductive MOF thin films on wafer-scale substrates. This approach produces highly crystalline, continuous films with well-defined patterns, while accommodating diverse substrates and remaining compatible with standard micro/nanofabrication processes. By integrating these films into MOFECT arrays, we demonstrate their potential for neuromorphic computing through programmable synaptic plasticity and spatiotemporal information processing. By integrating these films into high-density MOFECT arrays on 4-inch wafers, we demonstrate programmable synaptic plasticity, spatiotemporal information processing, and high-accuracy CNN-based handwritten-digit recognition, highlighting their potential for neuromorphic computing and brain-inspired hardware systems. More broadly, this work establishes an adhesion-guided interfacial coordination strategy that bridges scalable materials fabrication and electronic device integration, opening new opportunities for conductive MOF-based electronics in next-generation intelligent systems.

## Data availability

The data that support the findings of this study are available from the corresponding author upon request.

## Acknowledgments

This work was financially supported by the National Key R&D Program of China (Grant No. 2023YFE0206400), National Natural Science Foundation of China (Grant No. 62374008, No. 22171185, No. 22575005) and the Clinical Medicine Plus X-Young Scholars Project at Peking University, backed by the Fundamental Research Funds for the Central Universities. We appreciate the Molecular Materials and Nanofabrication Laboratory (MMNL) in the College of Chemistry and Electron Microscopy Laboratory of Peking University for the support of instruments to perform device fabrication and characterization. We acknowledge the in-house X-ray scattering beamline of the National Engineering Research Center for Colloidal Materials, Shandong University, for beamtime and technical support. The authors acknowledge the High-Performance Computing Platform of Peking University for supporting the computational work.

## Author contributions

Z.P. and S.Z. contributed equally to this work. J.D. and Y.Z. conceived the idea and designed the experiments. Z.P., T.Z., and C.L. fabricated wafer-scale thin films and achieved high-resolution patterning. Z.P. performed the material characterization. Z.P. and S.Z. fabricated the MOFECT devices and conducted the electrical measurements. Z.C. performed theoretical calculations based on Fick’s law. S.C. also contributed to the fabrication of MOFECT devices. B.J. provided guidance at the early stage of the experimental work. S.Z. and L.W. carried out the CNN simulations. C.L. and Y.L. synthesized the FHHTP samples. H.C. contributed to the mechanistic analysis and manuscript revision. H.Z. contributed to the discussion of the mechanism. J.G. performed the TEM characterization. H.Z. contributed to figure design and preparation. Z.P., C.L., Z.C., S.L., and Y.L. carried out wafer-scale photography and video recording. Z.Y. performed the DFT simulations and contributed to manuscript revision. T.C. contributed to manuscript revision. Z.P., S.Z., Y.Z., and J.D. analyzed the experimental data and wrote the manuscript. J.D. and Y.Z. supervised the project. All authors contributed to data analysis and provided feedback on the manuscript.

## Competing interests

Peking University has filed a Chinese patent application related to this work (application no. 202611732197.7; status: pending). The inventors are J.D., Y.Z., Z.P. and S.Z. The patent application covers specific aspects of the work reported in this manuscript, including the fabrication and patterning methods of conductive MOF films and their applications in electronic devices. The other authors declare no competing interests.

## Additional information

Supplementary information